# Violation of detailed balance and ground-state instability in heterogeneously retarded Hamiltonians

**Yanir Harel[1,3], Shalom Rosner[1,3], Shilo Glam[1], Ronit D. Lipsker[1], Tal Halevi[1] & Ido Kanter[1,2,*]**

[1]Department of Physics, Bar-Ilan University, Ramat-Gan, 52900, Israel.

[2]Gonda Interdisciplinary Brain Research Center, Bar-Ilan University, Ramat-Gan, 52900, Israel.

[3]These authors contributed equally: Yanir Harel, Shalom Rosner

[*]Contact author: ido.kanter@biu.ac.il

Macroscopic physical spin systems are typically theoretically examined or simulated using sequential updating (SU) and random sequential updating (RSU) on a lattice or in the mean-field limit, excluding the delay variability among interacting particles. This study examines the dynamics of small heterogeneously retarded Ising Hamiltonian circuits with delays exceeding the spin response time. At zero temperature, SU produces long-loop flows in which the ground state is unstable. A one-loop circuit is a function of the greatest common divisor of its delays and is the least common multiple of a few loop circuits. Under RSU, convergence times to a fixed point above the ground state scale cubically with loop size. The average loop energy can be lower than the fixed-point energy, indicating an energy-lowering mechanism when the ground state is unstable. At finite temperatures, both SU and RSU, including population dynamics, exhibit significant deviations from the Gibbs distribution and violations of detailed balance, with even energy decreasing as temperature increases. The results call for their confirmation in counterpart experimental of uncondensed integrated circuits and in larger network simulations. These research directions extend beyond conventional physics research and may provide new insights into physical phenomena.

Macroscopic Hamiltonian spin systems are typically examined theoretically or simulated on a lattice[1,2] or in the mean-field limit[3], where variability in the delays among interacting particles is excluded. This assumption simplifies the theoretical techniques in which the next state of the entire system is stochastically determined by its current state, as is the next selected state of a spin in simulations. This type of dynamics is synchronous at the level of an entire system update, an epoch, but asynchronous among spins. Such dynamics are commonly assumed a prerequisite for achieving a Gibbs distribution at equilibrium while satisfying the detailed balance condition. Conversely, parallel dynamics that violate these fundamental physical features can result in short cycles at zero temperature[4,5].

Simulations of microscopic or macroscopic spin systems at zero or finite temperatures can be performed using sequential or random sequential dynamics, where both conserve the detailed balance condition[6]. They both result in equilibrium states with identical statistical physical properties and converge to the ground-state energy at vanishing temperatures.

Justification for the sequential updating (SU) and random sequential updating (RSU) dynamics of spin systems stems from the ratio of the information propagation delay between interacting spins, $t_T$, to the spin response time, $t_R$. For instance, the distance between atoms in a lattice is of the order of $10^{-10}m$, hence $t_T$ between neighboring spins in ferromagnetic materials is of the order of $10^{-18}s$. In disordered spin systems, such as spin glasses[7], where two spins can be separated by a few nonmagnetic atoms, $t_T \sim 10^{-17}\ s$. Conversely, the spin-flip duration, $t_R$, typically exceeds the order of $10^{-15}\ s,$ and its variance is of the same order[8-11], resulting in $t_T \ll t_R$.

Assume that two Ising spins are connected by a ferromagnetic interaction $J$ and that their initial states are up and down for spins A and B, respectively. Spin B receives the signal to flip up, whereas spin A receives the signal to flip down. For instance, the wide distribution of $t_R$ causes spin B to flip first. Since $t_T \ll t_R$, spin A is instantaneously influenced by the new state of spin B. Sequential dynamics stems from the difference between these timescales. After $O(t_R)$, the system is in its ground state at zero temperature ($T = 0$), in which the two spins are either both up or both down. Conversely, parallel dynamics forms a loop of alternating up–down and down–up states, with an energy of $2J$ compared with the ground-state energy of $-2J$.

In this work, heterogeneously retarded Hamiltonians[12-17] of small Ising spin circuits are examined in the limit where $t_T \sim t_R$[18]. This limit violates the assumption that spins are instantaneously informed of the states of their neighboring spins. This limit gives rise to dynamics with memory[19-22], in which the induced field on a spin contains terms of past states of the connecting spins, according to their interaction delays. To reflect physical reality, spins are assumed to continuously broadcast their states over time. This behavior differs from that of spiking units such as neurons[23] or pulsed lasers[24], which rest after an evoked spike.

The first part of this paper describes the different dynamic behaviors of such small spin circuits under SU and RSU at zero temperature. SU terminates in a long cyclic flow loop, whereas RSU converges to a fixed point (FP) after a long transient related to the SU loop size[25]. For both dynamics, the ground-state energy (the lowest possible energy) was unstable and could be reached only momentarily. The average energy along a loop can be lower than the FP energy $E_{fp}$, indicating a mechanism for lowering the energy when the ground state is unstable. The second part of the paper examines both dynamics at finite temperatures, including population dynamics[26-29] of the small spin circuits, indicating significant deviations from the Gibbs distribution and violations of detailed balance and demonstrating that the average energy can decrease with increasing temperature in the low-temperature range. Finally, the future theoretical and experimental research directions are discussed.

## ***Two Ising spin circuit at T = 0***

The setup consists of two Ising spins, A and B, connected by two symmetric delay routes, $\tau_1^{AB}$ and $\tau_2^{AB}$, with interaction strengths $J_1^{AB}$ and $J_2^{AB}$, respectively (Fig. 1(a)), where $J_2^{AB} < 0$ and $|J_2^{AB}| > J_1^{AB} > 0$. Regardless of which of the four different initial conditions is assigned to spins A and B, at $T = 0$, SU dynamics terminate in a loop after a short transient (Fig. 1(b)). An analytical proof (see Supplementary Information) supported by the simulation results for various delays (Fig. 1(c)–(d)) indicates that the loop size, $L$, is a function of the greatest common divisor (GCD)[30-32], $g$, of the two delays

$$g = GCD\left(\tau_1^{AB}, \tau_2^{AB}\right) \tag{1}$$

This represents the time lag between two consecutive dynamic steps after a short transient from the initial condition. Assuming $\tau_2^{AB} > \tau_1^{AB}$, the loop size, $L$, is given by

$$L = \frac{2\tau_2^{AB}}{g} + 2 \cdot \left[1 - mod\left(\frac{\tau_2^{AB}}{g}, 2\right)\right] \tag{2}$$

where $\frac{\tau_2^{AB}}{g}$ stands for the number of memory steps between consecutive updates (see Supplementary Information for the proof of Eq. (2)). The main contribution to $L$ stems from the term containing GCD of the circuit’s delays (Eq. (2)), and the last correction term stems from the necessity to close the loop under SU for even $\frac{\tau_2^{AB}}{g}$ (Fig. 1(b)). For large $g$, where for instance $\tau_2^{AB}$ is a large prime number and $\tau_1^{AB}$ is smaller, a large $L$ is formed (Fig. 1(d)). It diverges for an irrational ratio between the two delays, e.g., $\tau_1^{AB} = 1$ and $\tau_2^{AB} = \sqrt{2}$. In this limit, the time lag between consecutive updating steps decreases as the dynamics evolve, and the number of memory steps required to control the dynamic diverges. Interestingly, in this limit, the dynamics occupy only three out of the four possible states of the two spins. In addition, this behavior represents a type of dynamical zero-temperature entropy[33,34], in which the information required to describe the flow diverges.

The energy along the loop fluctuated, and the ground-state energy, $E_{gs}$, was unstable (Fig. 2(a)). For instance, for $\tau_1^{AB} = 1$, $\tau_2^{AB} = 1.7$, $J_1^{AB} = J$, and $J_2^{AB} = -2J$, $E_{gs} = -6J$ (the factor of $2$ in the definition of $E$ is a convention; see Supplementary Information). This system must simultaneously satisfy $J_1^{AB} > 0$ at $t - 1$ with either the $+ +$ or $- -$ state and $J_2^{AB} < 0$ at $t - 1.7$ with either the $+ -$ or $- +$ state; hence, the ground-state stability is violated. $E_{gs}$ can be reached momentarily at some steps (Fig. 2(a)). The FP energy, $E_{FP} = -2J$, of such a circuit corresponds to either $+ -$ or $- +$, much above $E_{gs}$; in either state, the absolute strongest interaction is satisfied. Simulation results indicate that, as $\tau_2^{AB}$ increases with integer n (Fig. 2(b)), the average energy along the loop, $< E_L >$, is lower than $E_{FP}$ and decreases towards $E_{gs}$ according to a power-law with a unity exponent, with different prefactors for even and odd integers (Fig. 2(b)). Since $L \propto n$ (Fig. 1(c)) and $\left(< E_L > - E_{gs}\right) \propto \frac{1}{n}$ (Fig. 2(b)), the formation of large $L$ could provide a mechanism for lowering the energy below $E_{FP}$ towards $E_{gs}$ when it is unstable.

For all the considered values of delays and interaction strengths, only two types of stationary solutions were obtained: either $L$, as defined by Eq. (2), or a FP. Even for some non-frustrated loops[35,36], $J_2^{AB} > 0$, $L$ (Eq. (2)) can be obtained for some of the four initial conditions.

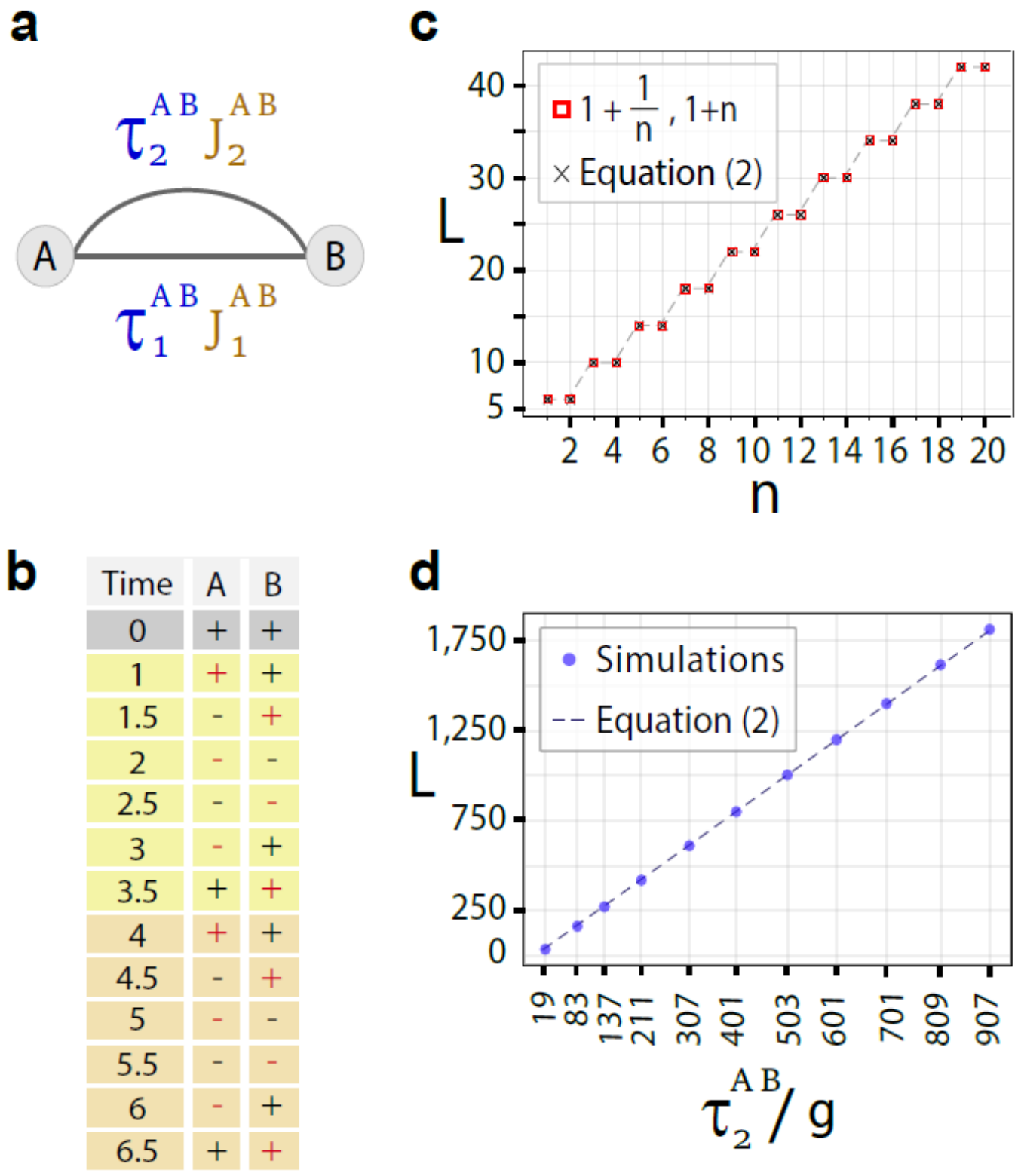

| Time | A | B |
| --- | --- | --- |
| 0 | + | + |
| 1 | + | + |
| 1.5 | - | + |
| 2 | - | - |
| 2.5 | - | - |
| 3 | - | + |
| 3.5 | + | + |
| 4 | + | + |
| 4.5 | - | + |
| 5 | - | - |
| 5.5 | - | - |
| 6 | - | + |
| 6.5 | + | + |

FIG. 1. Loop size under SU for two-spin circuits. (a) Schematic of a two-spin Ising circuit. (b) SU for $\tau_1^{AB} = 1$ and $\tau_2^{AB} = 1.5$ starting from the $++$ state, with alternately updated spins denoted in red, resulting in $L = 6$ (yellow and orange backgrounds). (c) Loop size $L$ from Eq. (2) matching simulations results for $\tau_2^{AB} = 1 + 1/n$ (or $1 + n$), where $n$ is an integer, and $\tau_1^{AB} = 1$. (d) $L$ as a function of $\frac{\tau_2^{AB}}{g}$ prime and $\tau_1^{AB} = 1.7$ (Supplementary Information).

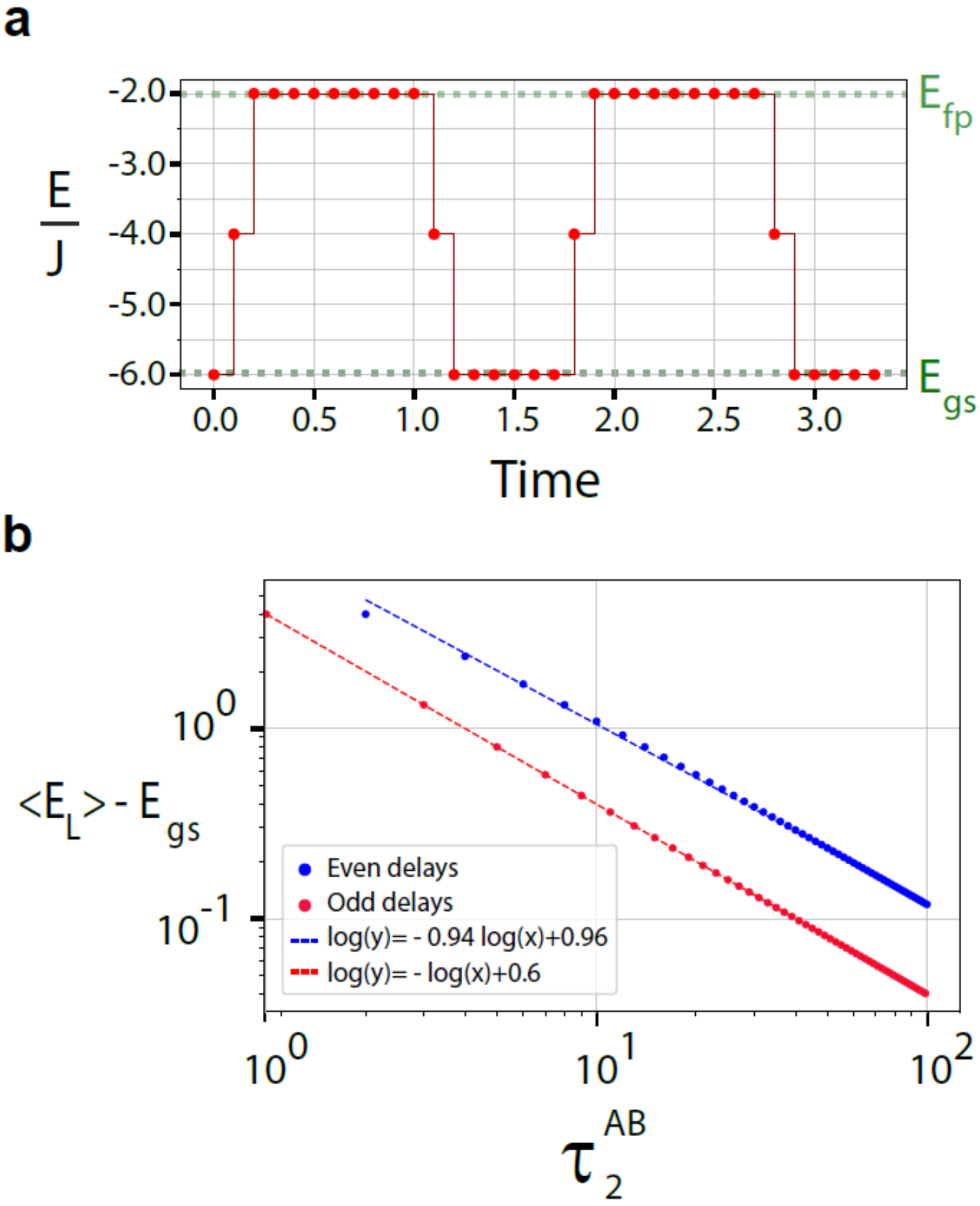

FIG. 2. Energy of the two-spin circuit. (a) Energy along $L = 34$ for $\tau_1^{AB} = 1$, $\tau_2^{AB} = 1.7$, $J_1^{AB} = 1$, and $J_2^{AB} = -2$ (Fig. 1(a)), where $E_{gs} = -6J$ and $E_{fp} = -2J$. (b) Log-log scale of $< E_L > -E_{gs}$ as a function of integer $\tau_2^{AB}$ for the circuit in panel a (Supplementary Information).

### ***Three-spin Ising circuits at T = 0***

A more natural heterogeneously retarded circuit in which each pair of spins is connected by a single interacting route is a triangle of three spins (Fig. 3(a)). SU simulations of frustrated triangles resulted in the following loop sizes (Fig. 3(b)).

$$L = 2C_1 + mod[(1 - \Delta), 3] + mod[(2 - \Delta), 3] \tag{3}$$

$$C_1 = \frac{\tau^{AB}}{g} \tag{4}$$

where $\tau^{AB}$ denotes the largest delay.

$$\Delta = mod(C_1, 3) \tag{5}$$

and

$$g = GCD(\tau^{AB}, \tau^{BC}, \tau^{AC}) \tag{6}$$

The main contribution to $L$ is again a function of the GCD of the circuit’s delays (Eq. (3)), whereas the last two contributions, which can take $0, 1,$ and $2$ values, stem from the necessity of closing the loop under SU. Here simulation results also indicate that, as $\tau^{AB}$ increases with integer $n$, $L \propto n$ (Eq. (3)) and $(< E_L > -E_{gs}) \propto \frac{1}{n}$ (Extended Data Fig. 1), further supporting the mechanism for lowering the energy towards $E_{gs}$ with increasing $L$ when it is unstable. An important question is whether the formation of large $L$ demands large $\frac{\tau^{AB}}{g}$, which can be achieved by tuning delays to high decimal precision or using large prime delays.

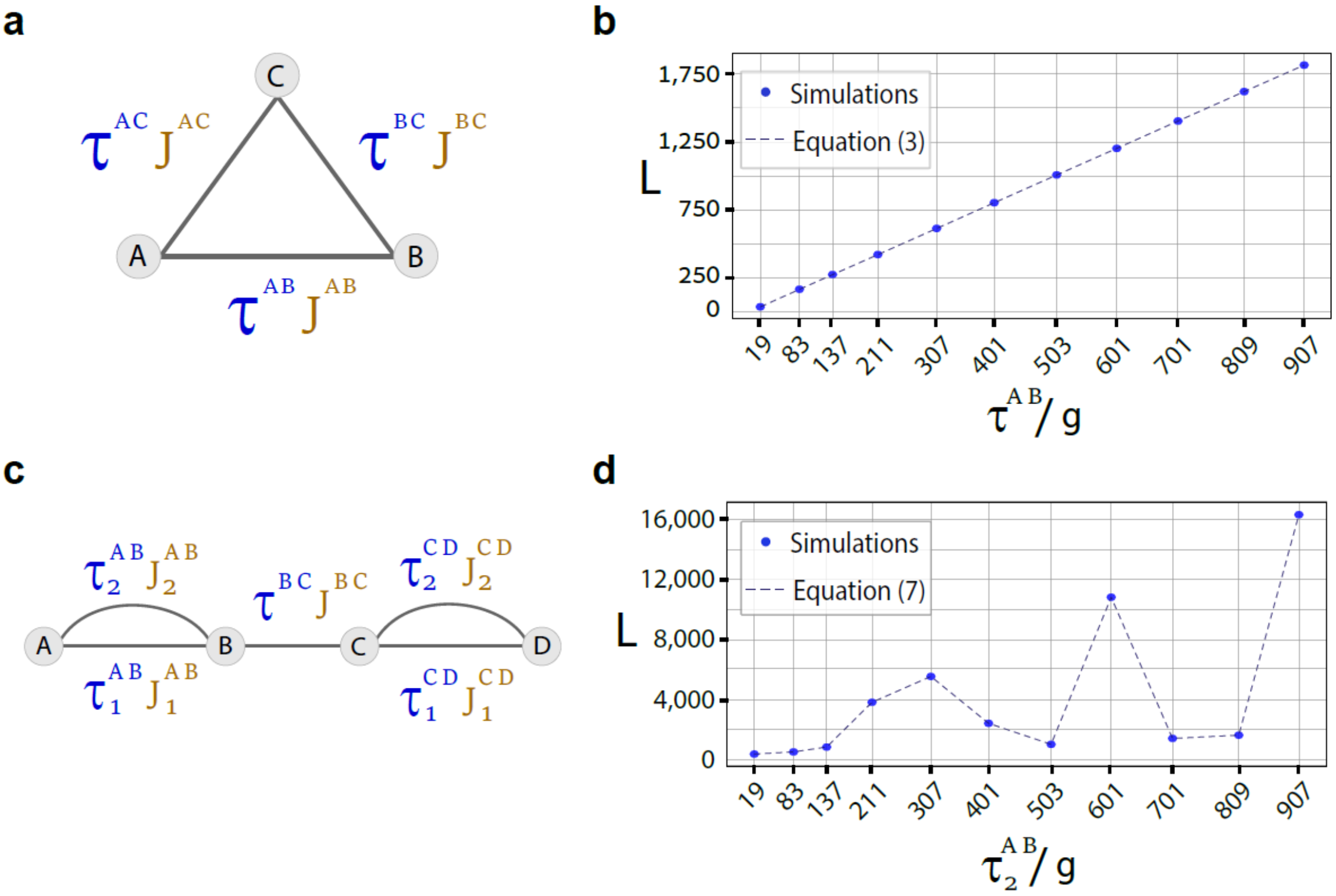

FIG. 3. Loop size under SU for three- and four- spin circuits. (a)+(c) Schematic of a heterogeneously retarded three-spin and four-spin circuits, respectively. (b) $L$ as a function of $\frac{\tau^{AB}}{g}$ in panel a**,** where $\tau^{BC} = 1.5, \tau^{AC} = 1, J^{AB} = -2, J^{BC} = 1.1,$ and $J^{AC} = 1$. (d) $L$ as a function of $\frac{\tau_2^{AB}}{g}$ for the four-spin circuit ($\tau_1^{AB} = \tau_1^{CD} = 1, \tau^{BC} = 0.5, \tau_2^{CD} = 1.7, J_1^{AB} = 1, J_2^{AB} = -2, J^{BC} = 0.5, J_1^{CD} = 1, J_2^{CD} = -2)$ (Supplementary Information).

### ***Four-spin circuit at T = 0***

The architecture examined consists of two pairs of spins (as shown in Fig. 1(a)) connected by an interaction pathway with a short delay. The entire circuit consists of five delays and two loops (Fig. 3(c)). The loop size, $L$, is the least common multiple ($lcm$)[5,37] of the effective loop sizes of the two pairs (Fig. 3(d)) and is given by

$$L = lcm(L_{eff1}, L_{eff2}) \tag{7}$$

where

$$L_{eff1} = 2 * C_1 + mod(1 - \Delta_1, 4) + mod(3 - \Delta_1, 4)$$

$$L_{eff2} = 2 * C_2 + mod(1 - \Delta_2, 4) + mod(3 - \Delta_2, 4) \tag{8}$$

Here, $\Delta$ is defined in Eq. (5) and

$$C_1 = \frac{delay(|J_{max1}|)}{g}, \qquad C_2 = \frac{delay(|J_{max2}|)}{g} \tag{9}$$

where $delay(|J_{max1}|)$ represents the delay associated with the interaction with the greatest absolute strength of the first pair, and similarly for the second pair and

$$g = \text{GCD}(all\ five\ delays) \tag{10}$$

The modulo by $4$ (Eq. (8)) stems from the necessity of closing the loop, where a maximum of three additional steps are required until a spin is updated again under SU. This circuit demonstrates how a large $L$ is achievable as the $lcm$ of two smaller circuits, which in some cases equals the product of the two loop sizes. The generalization of $L$ to additional pairs connected in series was confirmed in some limited cases.

### ***Spin circuits under RSU at T = 0***

Under RSU, the dynamics converge at FP (Fig. 4), where $E_{gs}$ is unstable and $E_{fp} > E_{gs}$. For two- and three-spin circuits (Fig. 1(a) and Fig. 3(a)) initialized in a loop using SU warm-up steps, the number of convergence steps required to a FP scale as $L^3$ (Fig. 4(a)). For the four-spin circuit (Fig. 3(c)), the scaling relationship is as follows (Fig. 4(b)):

$$F(L_1, L_2) = L_1^3 + L_2^3 - \left(\frac{1}{L_1^3} + \frac{1}{L_2^3}\right)^{-1} \tag{11}$$

where $L_1$ and $L_2$ are the loop sizes obtained for the isolated left and right pairs (Fig. 3(c)), respectively. $F(L_1, L_2)$ denotes the sum of the independent convergence steps of each pair minus the contribution from their parallel summation (the last term in Eq. (11)). The importance of this correction was confirmed for $L_1 \approx L_2$, resulting in $F(L_1, L_2) \approx 1.5L_1^3$. This suggests a general scaling relationship. For instance, when an additional third pair is connected in series to the first two (Fig. 3(c)), the relationship becomes

$$F(L_1, L_2, L_3) = L_1^3 + L_2^3 + L_3^3 - \sum_{(i,j)} \left(\frac{1}{L_i^3} + \frac{1}{L_j^3}\right)^{-1} + \left(\frac{1}{L_1^3} + \frac{1}{L_2^3} + \frac{1}{L_3^3}\right)^{-1} \tag{12}$$

where $(i, j)$ represents the three different pairs, and the numbers of convergence steps scale as $F(L_1, L_2, L_3)$ (Extended Data Fig. 2). For $L_1 \approx L_2 \approx L_3$, it was confirmed that $F(L_1, L_2, L_3) \approx$ $\frac{11}{6}L_1^3$ and for $L_1 \gg L_2, L_3$, $F(L_1, L_2, L_3) \approx L_1^3$ (Extended Data Table 1). Convergence to a FP demonstrates that heterogeneously retarded Hamiltonians exhibit different dynamics under SU and RSU, a feature that is absent in spin systems without delays. Conversely, for irrational ratios between delays, for example, a two-spin circuit, the dynamics under RSU do not converge to a FP because the number of memory steps required to determine the dynamics diverges, and the probability that all corresponding states are identical vanishes. This is the first mathematical limit where neither SU nor RSU converges to FP, in contrast to Hamiltonian spin circuits without delays.

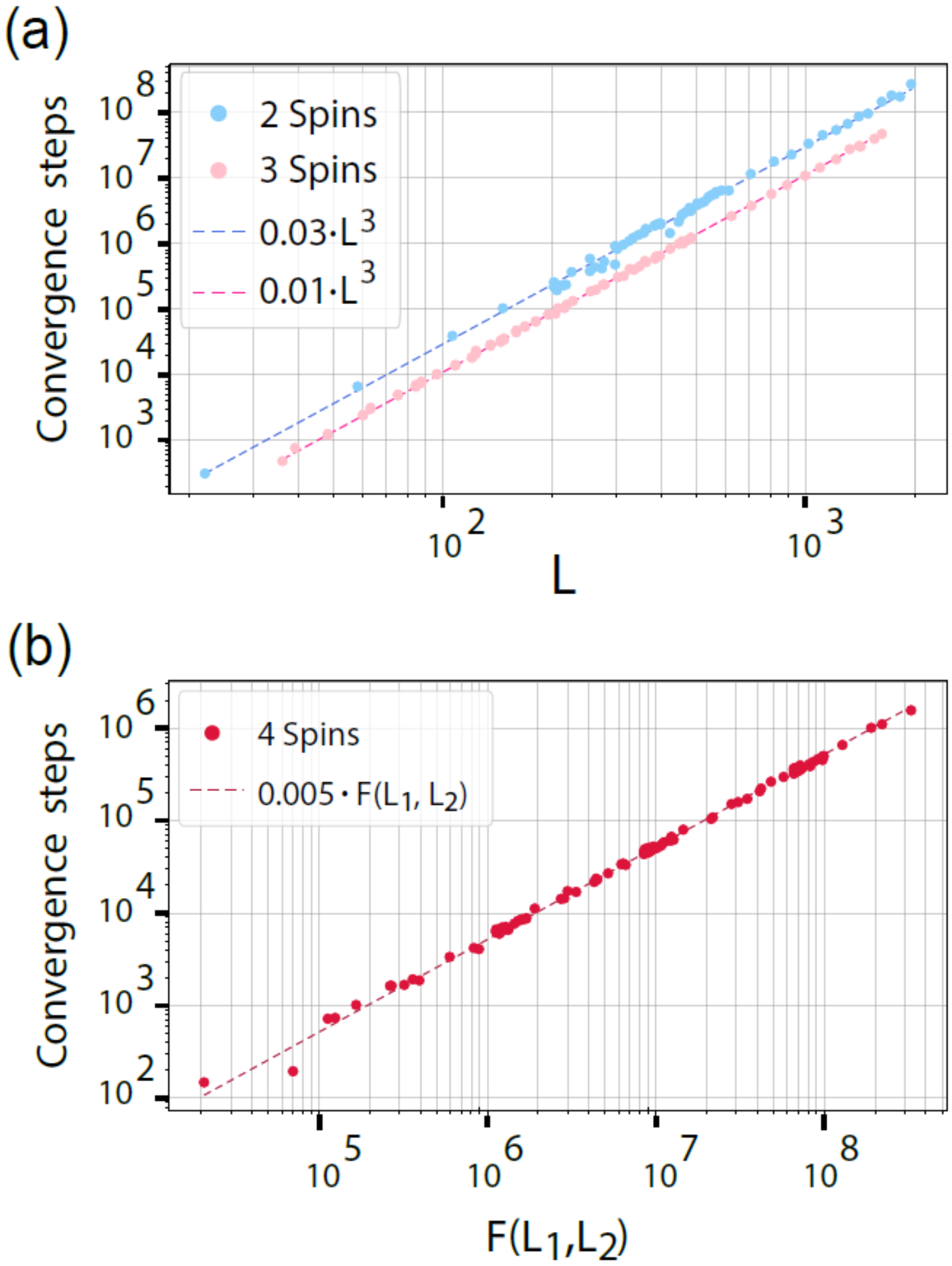

FIG. 4. Convergence steps to a FP under RSU. (a) Log-log scale of the convergence steps as a function of $L$ for two- and three-spin circuits (Fig. 1(a) and Fig. 3(a)). (b) Similar to panel a for the four-spin circuit (Fig. 3(c)) and $F(L_1, L_2)$ as in Eq. (11). Each point in both panels was averaged over $500$ runs and error bars are less than symbol sizes.

### ***Violation of Gibbs distribution in spin circuits at finite T***

The Monte Carlo simulations of the two-spin circuit (Fig. 1(a)) yielded the following results: at $T = 0$, $E_{fp}$ under RSU can be higher than the average energy along the loop, $< E_L >$, obtained under SU (Fig. 5(a)). The latter is higher than that of unstable $E_{gs}$, which can be achieved only temporarily (Fig. 2(a)). For this circuit and for all $T$, the average energy, $< E >$, obtained under SU is lower than that obtained under RSU, with the energy gap diminishing at high temperatures (Fig. 5(a)). This stems from the lower energy of the loop attractor, $L$, under SU. In addition, the energy decreased with increasing temperature at low temperatures (Fig. 5(a)). All of these features indicate a violation of the detailed balance.

Under population dynamics, each spin is represented by a cluster of $N$ spins (Fig. 5(b)), where the interactions among the clusters follow the configuration of a two-spin circuit (Fig. 1(a)). Intra-cluster interactions were excluded, and the interaction strengths of all pairs of spins belonging to the two clusters were rescaled by $1/N$ compared to those in the spin circuit (Fig. 1(a)). The initial condition is defined by the magnetization, $m \, \epsilon \, [-1, 1]$, of each cluster. Over a large temperature range, SU of the clusters forms a loop identical to that obtained for corresponding two-spin circuit. For comparison, $m$ of each cluster at each step is clipped to $\pm 1$ (Fig. 5(c)). The loop-flow stability was confirmed through long simulations and was expected to be similar to the ergodic time in mean-field Ising ferromagnetic systems, which diverges exponentially with $N$. A significant deviation from the Gibbs distribution was evident; for instance, the average energy varied nonmonotonically with $T$ (Fig. 5(a)).

Under RSU, the dynamics terminate at a FP, as in the case of spin circuits at $T = 0$ (Fig. 1(a), Fig. 3(a), and Fig. 3(c)), where $E_{fp} > E_{gs}$. $< E >$ varies nonmonotonically with $T$ (Fig. 5(a) and Fig. 6(a)), a feature that clearly violates detailed balance. In the trivial limiting case with infinite temperature, all states have the same probability, delays are irrelevant to the dynamics, and detailed balance is recovered. Further investigation is required to determine whether the transition to this limit is continuous or discontinuous. Similar conclusions were drawn for the population dynamics of the three-spin circuit (Fig. 6(b)). Under SU of the clusters, population dynamics forms an identical $L = 12$ obtained for the corresponding three-spin circuit at $T = 0$. For comparison, $m$ of each cluster at each step is clipped to $\pm 1$ (Fig. 6(c)). Note that $m$ of the second population deviates much more from $\pm 1$ than the other two populations, which stems from the relatively lower local field resulting from the selected circuit interaction strengths. Similar phenomena were observed in the simulations of the four-spin circuit (Fig. 3(c)). In addition, for three-spin circuits (Fig. 3(a)) with other delays, $< E >$ under SU can exhibit a plateau over a range of low temperatures, a feature that is also inconsistent with detailed balance.

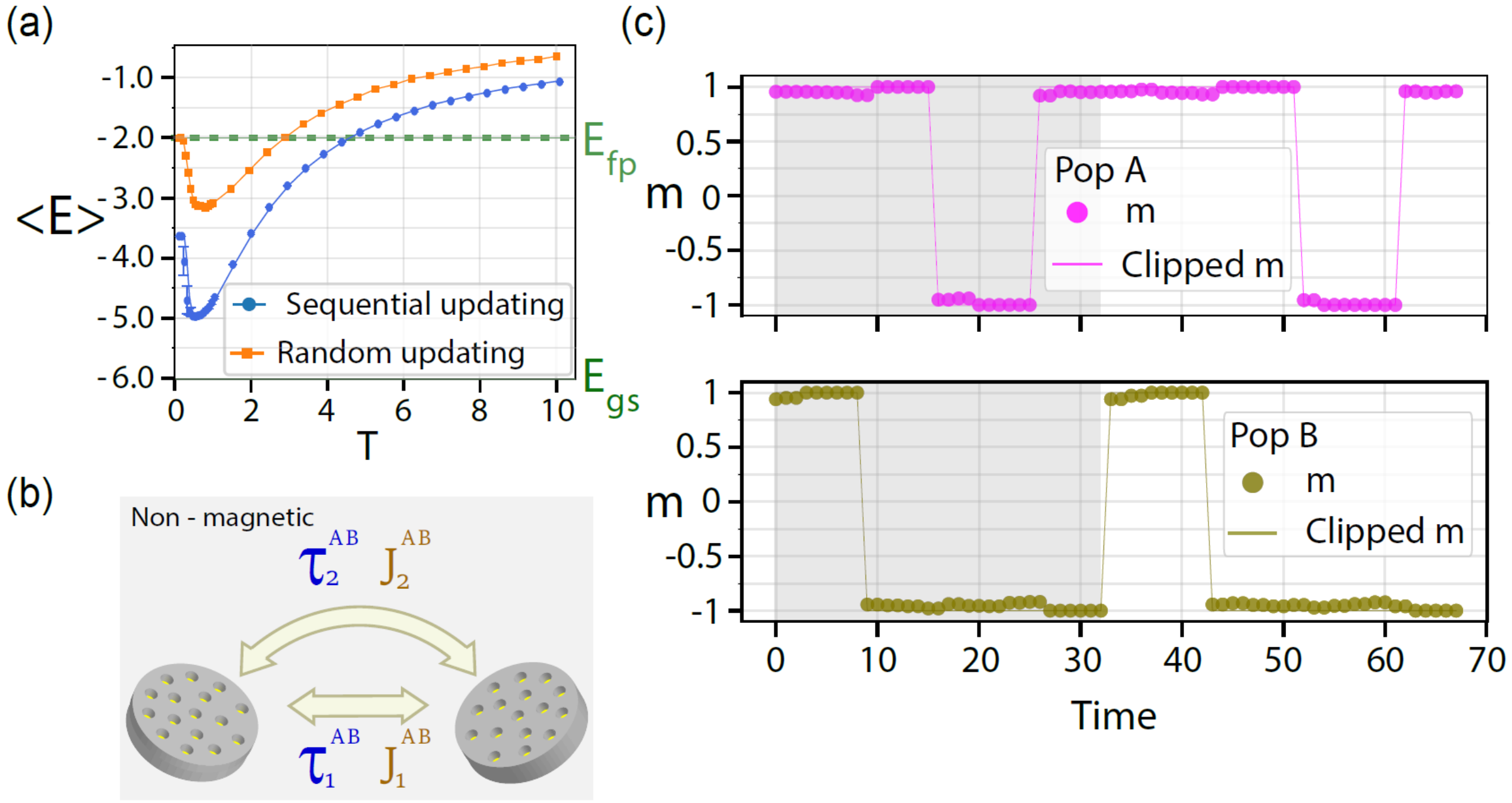

FIG. 5. Significant deviation of heterogeneously retarded spin circuits from the Gibbs distribution. (a) Average energy, $< E >$, of the two-spin circuit (Fig. 1(a)) as a function of $T$, under SU (blue) and RSU (orange), where $\tau_1^{AB} = 1, \tau_2^{AB} = 1.7$, $J_1^{AB} = 1$ and $J_2^{AB} = -2$ (Supplementary Information). (b) Schematic of the corresponding population dynamics (Fig. 1(a)), with the yellow circles representing spins in the cluster. (c) Magnetization, $m$, under SU, $T = 0.5$ and its $\pm 1$ clipped values along two $L = 34$ for each population (Pop), using $N = 500$. The first $L = 34$ is indicated by the gray background (See Supplementary Information for details).

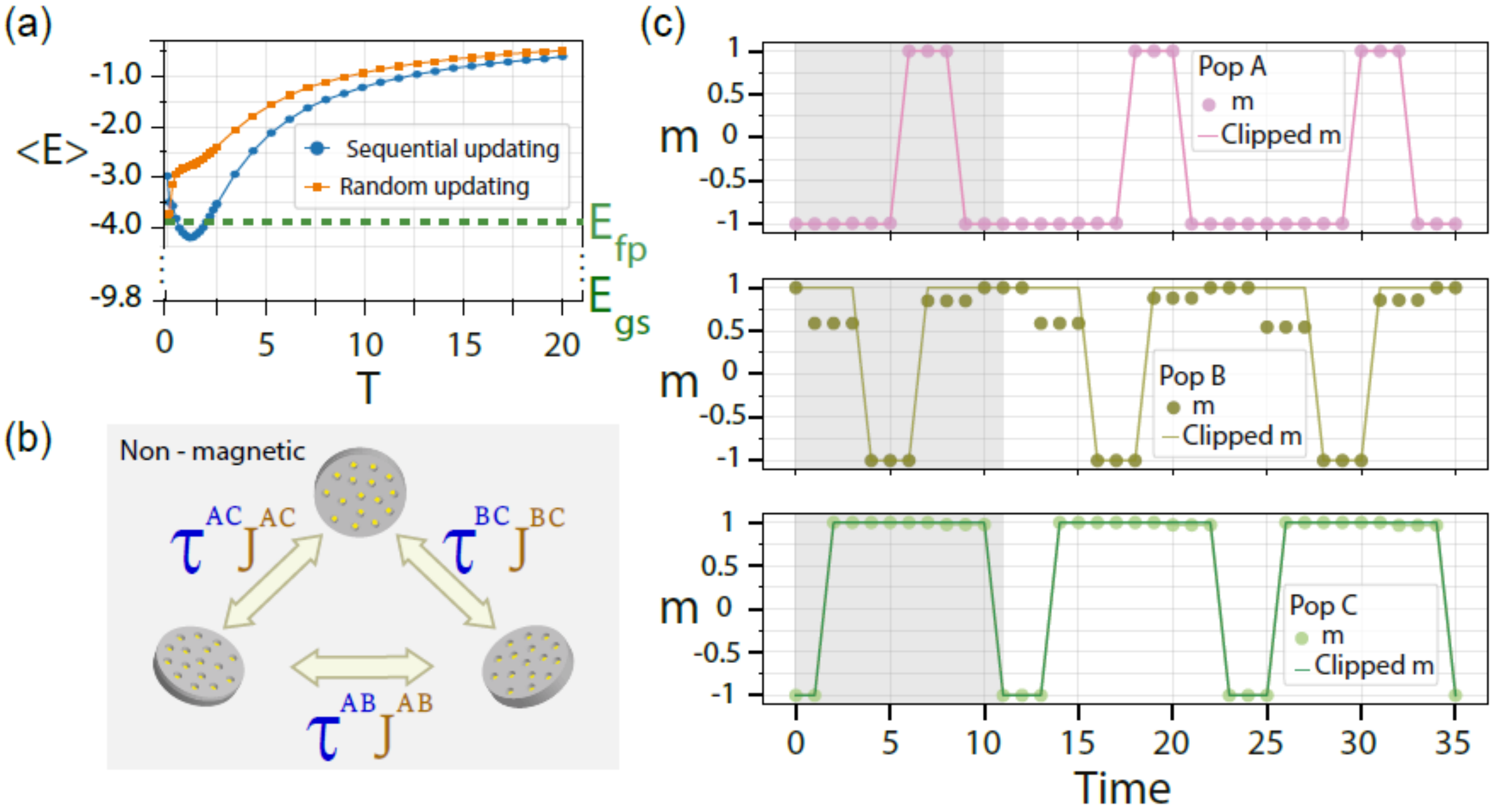

FIG. 6. Significant deviation of a heterogeneously retarded three-spin circuit from the Gibbs distribution. (a) Average energy, $< E >$, of the three-spin circuit (Fig. 3(a)) as a function of $T$, under SU (blue) and RSU (orange), where $\tau^{AB} = 4, \tau^{BC} = 4$, $\tau^{AC} = 5$, $J^{AB} = 1.5, J^{BC} = 1.6$, and $J^{AC} = -1.8$ (Supplementary Information). (b) Corresponding population dynamics of the three-spin circuit (Fig. 3(a)). (c) Magnetization, $m$, at $T = 0.09$ and its $\pm 1$ clipped values for each population (Pop) along three $L = 12$ for the circuit in panel a under SU using $N = 500$. The first $L = 12$ is indicated by the gray background (See Supplementary Information for details).

## ***Physical implications and future research direction***

The dynamics of the heterogeneously retarded spin Hamiltonians indicated a violation of detailed balance, and $E_{gs}$ was found to be unstable. In addition, under both SU and RSU, $< E >$ can decrease with increasing temperature in the low-temperature range in some circuits and can remain constant over a range of low temperatures for some other circuits. This phenomenon represents a negative heat capacity which was reported in systems including gravitational influence[38-40]. Its consistency with the second law of thermodynamics requires further understanding as well as the estimation of the entropy at low temperatures[41].

At $T = 0$, $< E >$ is above $E_{gs}$ and, under SU, can be below $E_{fp}$ obtained under RSU. For integer delays where $n$ is the largest, $L \propto n$ while $\left(< E_L > - E_{gs}\right) \propto \frac{1}{n}$ hinting on a mechanism for lowering the energy with $L$ towards $E_{gs}$ when it is unstable (Extended Data Fig. 1). Nevertheless, the quantitative interplay between $< E_L >$ and $L$ is yet unclear, since circuits of the same type but with different non-integer delays can yield the same $L$ but different $< E_L >$ (Extended Data Fig. 3), and lie on different trend lines (Fig. 2(b)). Population dynamics under SU at finite temperatures maintain the same $L$ as that obtained at $T = 0$ for the same spin circuit, with $< E >$ falling below $E_{fp}$ obtained under RSU (Fig. 5(a)). These new physical phenomena were obtained at the regime where the delays among the interacting spins were greater than their internal response times to the induced magnetic field.

Confirming the reported phenomena in counterpart experimental setups remains challenging because atoms with magnetic moments must be separated by at least $0.1$ micrometers, $t_T \sim 10^{-15}s$, resulting in weak interaction strengths. The robustness of the results under population dynamics and at finite temperatures suggests a possible way to overcome this difficulty. Preliminary results were also found to be robust to the addition of time-dependent random jitters to the delays, representing the distribution of response times of each spin. Nevertheless, the exclusion of intra-cluster interactions presents additional experimental difficulties.

The reported phenomena were demonstrated for frustrated loops but can also be found in some non-frustrated circuits, although their classification is still unclear. In addition, the findings for small circuits need to be extended to larger networks with different distributions of interaction strengths. It is possible that a new type of glassy behavior that violates the detailed balance will be identified, in which the spins remain unfrozen and the entire system evolves at low temperatures in the proximity of large loops. Another interesting viewpoint regarding the obtained dynamics is that the loop represents a superposition of the spin states. The readout of the system’s state is time dependent, making its outcome difficult to predict. Although this behavior differs from quantum phenomenon, it suggests a limited analogy.

Brain dynamics also consist of heterogeneous time-dependent delays with large jitters[42,43]. However, biological neural networks differ from physical systems in several aspects. Inputs to a neuron arrive at relatively large time intervals, and the summation of many of them is required to activate the neuron and trigger firing. The ability to achieve meaningful dynamics requires neural integration and firing and threshold unit elements, with exclusively asymmetric interactions. In addition, a neuron fires through its axon[44] whereas the broadcast of a spin signal is, in principle, isotropic. Finally, a neuron becomes silent a short time after firing, in contrast to a spin that continuously broadcasts its state. Nevertheless, the reported results are expected to enrich our understanding of brain dynamics.

Finally, over the last two to three decades, the focus of physics research has shifted to the theoretical investigation and experimental development of various advanced miniaturized quantum systems, owing to their computational abilities and unique features[45-48]. They have been made smaller and densely packed to achieve faster operations[49,50]. This study suggests that new types of physical phenomena emerge in circuits with relatively large heterogeneous distances between atoms. These findings are expected to bring new horizons for investigating physical phenomena in uncondensed-designed materials and integrated circuits, extending beyond conventional research trends in physics.

# Supplementary Information

## 1. Proof for loop existence and its length for two-spin circuit

**Setup,** Two spins L, R ∈ {+, -}, with an initial state at time $t = 0$, are coupled by two retarded channels with positive rational delays $d_1 \neq d_2$ and interactions $|J_1| \neq |J_2|$ while both are not $0$, updated in sequential order with period $P = 2$. The state of the system at time $t$ is $x(t) = (L(t), R(t))$. The updated spin takes the sign of the field applied on it, $h(t) = J_1\, u(t - d_1) + J_2\, u(t - d_2)$, where $u(t)$ is the state of the partner spin at time $t$ after the update. Before the signal arrives $u(t < 0) = 0$. Let $g = gcd(d_1, d_2)$. The update times are $z \cdot d_1 + v \cdot d_2$, where $z, v$ are non-negative integers, not both $0$. After time $F = \frac{d_1 \cdot d_2}{g} - d_1 - d_2$ of the dynamics (Frobenius number), the time between updates is $g$. From this time on the dynamics can be described in update steps. Let $\tau$ count the updates, with $x(\tau)$ the state after update $\tau$, and let $\tau^*$ be the first step after time $F + max(d_1, d_2)$. From $\tau^*$ on, each delay $d_i$ reaches back exactly $\frac{d_i}{g}$ steps, and $D = \frac{max(d_1, d_2)}{g}$ is the longer delay in update steps. If $p$ and $p'$ are periods, so is $gcd(p, p')$ (Bézout's identity), so the least period $n$ divides every period, and if $p$ holds from step $\tau_1$ on, so does $n$, since $x(\tau + n) = x(\tau + n + jp) = x(\tau + jp) = x(\tau)$.

**Loop existence,** Every run ends in a loop, meaning that from step $\tau_0 \geq 0$ and with least period $n \geq 1$, $x(\tau + n) = x(\tau)$ for all $\tau \geq \tau_0$.

**Proof of loop existence,** We define a window at step $\tau \geq \tau^*$ as $W(\tau) = (mod(\tau, P); x(\tau - D + 1), \ldots, x(\tau))$. The phase $mod(\tau, P)$ defines which spin to update at step $\tau + 1$. That spin's new state is a function of the partner’s historic state between $1$ and $D$ steps back, so history before $D$ steps back can be neglected. After $\tau^*$, the number of steps each delay reaches back is constant, so the window update is the same at every step. The partner states that arrive at these delays are entries of $W(\tau)$. The next window $W(\tau + 1)$ is created by advancing the update phase, dropping the oldest entry and adding the newest one at $x(\tau + 1)$, so it is uniquely determined by $W(\tau)$. Each entry of a window is one of four states $(++, --, +-, -+)$, and the phase takes $P$ values. So, there are at most $P \cdot 4^D$ distinct windows. By pigeonhole the $P \cdot 4^D + 1$ windows $W(\tau), \ldots, W(\tau + P \cdot 4^D)$ cannot all be unique, so two of them are equal: $W(a) = W(b)$ for some $\tau \leq a < b \leq \tau + P \cdot 4^D$. We established that equal windows have equal successors, resulting in $W(a + j) = W(b + j)$ for every $j \geq 0$. The current state $x(\tau)$ is the last entry of $W(\tau)$, so $x(\tau + b - a) = x(\tau)$ for every $\tau \geq a$. The trajectory is therefore periodic from step $a$ on, with period $b - a$. Hence, the least period $n$ divides $b - a$.

**Loop size,** Let $\delta = \frac{d(|J_{max}|)}{g}$ be the strong channel delay in update steps after time $F + max(d_1, d_2)$, and $K = \delta + 1 - mod(\delta, 2)$ the smallest odd number $\geq \delta$. Then the loop size is either $n = 2K = 2\delta + 2(1 - mod(\delta, 2))$ or the system terminates at a fixed point ($n = 1$).

**Proof of loop size,** We first show that the state is swapped every K steps, so n divides 2K. We then rule out every divisor except 1 and 2K by counting how many changes fit in K steps. Write $d_s = \delta \cdot g$ and $d_w$ for the strong and weak delays. Once the strong signal has arrived (from time $d_s$ on), each update at time $t$ copies the state the partner had at time $t - d_s$ and multiplies it by the sign $s$ of the strong interaction. The weak term is too small to change the sign. From step $\tau^*$ on, time $t - d_s$ is exactly $\delta$ steps back. The partner is updated only at steps of the other parity, so its last update at or before $\delta$ steps back is $\delta$ steps back if $\delta$ is odd, or $\delta + 1$ steps back if $\delta$ is even, in both cases that is defined as $K$. Since each spin copies its partner, and the spin not updated at step $\tau$ copied at step $\tau - 1$ a value its partner still had at step $\tau - K$ ($K$ is odd), $x(\tau) = s\sigma x(\tau - K)$ for all $\tau > \tau^*$, where $\sigma(L, R) = (R, L)$ represents a swap operator, and $s$ is the sign of the strong interaction. Applying this twice gives $x(\tau) = s^2\sigma^2 x(\tau - 2K) = x(\tau - 2K)$. So, the system is $2K$-periodic from step $\tau^*$ on, meaning the loop has started by step $\tau^*$, and the loop size cannot be greater than $2K$. $n$ is then a divisor of $2K$ and holds from step $\tau^*$. If $n$ is odd then it is also a divisor of $K$, meaning $x(\tau) = x(\tau + K) = s\sigma x(\tau)$, so $L = sR$ for all $\tau \geq \tau^*$. Changing a single spin would break this, therefore this is a fixed point ($n = 1$).

If $n$ is even and $n < 2K$, then $n = 2m$ with $m$ an odd divisor of $K$ and $m < K$. To rule this out, we count changes:

(i) Before $d_s$, at most one change happens: If $d_w < d_s$, the updates before $d_s$ are at $d_w, 2d_w, \ldots$, each copies $w$ times the partner's current state, where $w$ is the sign of the weak interaction. After the first one the spins satisfy $L = wR$, the system stays frozen until the arrival of the strong interaction. If $d_s < d_w$, nothing happens before $d_s$.

(ii) From $d_s$ on, changes are only passed on: Suppose a spin changes at an update at time $t$, and its previous change at time $t'$ was also at or after $d_s$. Then $s \cdot u(t - d_s) \neq s \cdot u(t' - d_s)$, meaning its partner $u$ changed during the interval $(t' - d_s, t - d_s]$. We define the predecessor of the change at t as the last change of $u$ at or before $t - d_s$, it lies in $(t' - d_s, t - d_s]$. Two consecutive intervals, $(t'' - d_s, t' - d_s]$ and $(t' - d_s, t - d_s]$, never overlap, so each change has at most one predecessor (by definition) and is the predecessor of at most one change, so the changes create disjoint chains. A *chain* is a maximal sequence of changes $c_0, c_1, c_2, \ldots$ in which each $c_l$ is the predecessor of $c_{l+1}$. Each chain begins with a change that has no predecessor, the change before $d_s$ (at most one, by (i)) or the first change of either spin at or after $d_s$. Hence there are at most three chains, $C \leq 3$.

(iii) For $\tau > \tau^* + 2K$ (so that, by $2K$-periodicity, the spin's previous change is after $\tau^*$), the predecessor of a change at step $\tau$ is the partner's change at step $\tau - K$: by the swap, the partner changes at step $\tau - K$ exactly when the spin changes at step $\tau$, and $\tau - K$ is the partner's last update at or before step $\tau - \delta$. By $x(\tau) = s\sigma x(\tau - K)$, a change at that update always produces a change $K$ steps later. So, every surviving chain has exactly one change in any $K$ consecutive steps, and the number of changes in $K$ consecutive steps is equal to the number of surviving chains: $C \leq 3$. In $2K$ steps $L$ changes $C$ times (its own changes in the first $K$ steps plus $R$'s, by the swap) and returns to its value, so $C$ is even: $C \in \{0, 2\}$. Hence, the cases of $C = 1$ and $3$ are excluded.

(iv) Since $K - m$ is a multiple of $2m$ ($\frac{K}{m} - 1$ is an even number), $x(\tau + m) = x(\tau + K) = s\sigma x(\tau)$ for all $\tau \geq \tau^*$. Hence the changes repeat every $m$ steps, so every $m$ consecutive steps contain the same number of changes $C_m$, and a block of $K$ steps, made of $\frac{K}{m}$ such blocks, contains $C = \left(\frac{K}{m}\right) \cdot C_m$ changes. Since $\frac{K}{m} \geq 3$ and $C \leq 2$, $C_m = 0$. So, there are no changes, which contradicts n = 2m.

Therefore, there are only two possible flows, either a loop of length 2K or a fixed point.

## 2. Hamiltonian for the two-spin circuit

$$E(t) = -J_1 \cdot \left(s_1(t)s_2(t - \tau_1^{AB}) + s_1(t - \tau_1^{AB})s_2(t)\right) - J_2 \cdot \left(s_1(t)s_2(t - \tau_2^{AB}) + s_1(t - \tau_2^{AB})s_2(t)\right)$$

The ground-state energy (the energy of the state with the lowest energy), $E_{gs}$, is defined as the negative of twice the sum of the absolute values of the interactions, i.e., $-2 \cdot (|J_1| + |J_2|)$. The states of each spin and its induced local field have the same sign. The factor of 2 is a matter of convention in the calculation of $E_{gs}$.

## 3. Loop detection algorithm

The post-warm-up state history was examined by iteratively testing the candidate periods $p$. Starting with the minimum possible period, $1$, the sequence excluding the last $p$ elements is compared with the sequence excluding the first $p$ elements. If these two segments are identical, loop size $L$ is defined as the period. If they do not match, the period is increased in one step, and the comparison is repeated until a loop is detected (or not detected).

## 4. Simulation details and parameters for the figures:

FIG. 1. (c) $n$ values ranged from $1–20$. The loop detection algorithm was applied with $300$ warm-up steps and $2000$ validation steps. All initial states {++,--,+-,-+} resulted in the same $L$. (d) The loop size was determined for prime values of $\frac{\tau_2^{AB}}{g}$ using the loop detection algorithm with $200{,}000$ validation steps. All initial states resulted in the same $L$.

FIG. 2. (a) Energy, as defined in the Definitions section, was calculated over $5{,}000$ validation steps. $E_{fp}$ was derived by calculating the energy for the fixed-point states. $E_{gs}$ was calculated as the lowest achievable energy during the dynamics. It is equal to the negative of twice the sum of the absolute values of the interaction strengths, representing the maximal absolute field acting on each spin. (b) $\langle E_L \rangle - E_{gs}$ was calculated using the deviation from $E_{gs}$ described above, and the average was calculated over the loops. The results were averaged over at least $10$ independent runs, and the error bars $(10^{-5})$ were smaller than the symbols.

FIG. 3. (b)+(d) The loop size was determined for prime values of $\frac{\tau_2^{AB}}{g}$ using the loop detection algorithm with $200{,}000$ validation steps. All initial states resulted in the same $L$.

FIG. 4. (a)+(b) Warm-up steps were performed until a loop was found using the loop detection algorithm.

FIG. 5. (a) The system was simulated at $15$ linearly spaced temperatures between $0.1$ and $1$ and $20$ linearly spaced temperatures between $1$ and $10$, in addition to the $T = 0$ case. Each temperature was tested using $10$ unique random seeds, where each one of them was average over one million steps, producing noticeable error bars only where heat capacity is negative, and the maximal one is $0.25$. (c) Each population consisted of $500$ spins, with all spins initially set to the up state {+,+}. The plot shows $2L = 68$ over an interval in which the system has already entered the loop after $5000$ steps. The temperature was held constant at $T = 0.5$.

FIG. 6. (a) The system was simulated at $15$ linearly spaced temperatures between $0.1$ and $2.5$ and $20$ linearly spaced temperatures between $1$ and $20$, in addition to the $T = 0$ case. Each temperature was tested using $10$ unique random seeds, where each one of them was average over one million steps, producing the error bars $(10^{-3})$ were smaller than the symbols. (c) Each population consisted of $500$ spins, with all spins in population A initially set to the up state and all spins in populations B and C set to the down state {+,-,-}. The plot shows $3L = 36$

over an interval in which the system has already entered the loop after $5000$ steps. The temperature is held constant at $T = 0.09$.

## 5. Data for Equation 12

For the six-spin circuit composed of three coupled two-spin circuits in series, the number of convergence steps was determined through simulation as $K \cdot F(L_1, L_2, L_3)$, where $K = 0.0021$. Each point was validated across $500$ simulations, each with a unique random seed (Extended Data Fig. 2). This equation was also validated in the following three limiting cases (Extended Data Table 1): (1) $L_1 \gg L_2, L_3$, leading to the number of convergence steps $\approx K \cdot L_1^3$; (2) $L_1 \approx L_2 \approx L_3$, leading to the number of convergence steps $\approx K \cdot \frac{11}{6} L_1^3$; (3) $L_1 \approx 2L_2 \approx 4L_3$, leading to the number of convergence steps $\approx K * 1.014 \cdot L_1^3$. The results presented in Extended Data Table 1 were validated across $500$ simulations, each with a unique random seed.

# Extended Data

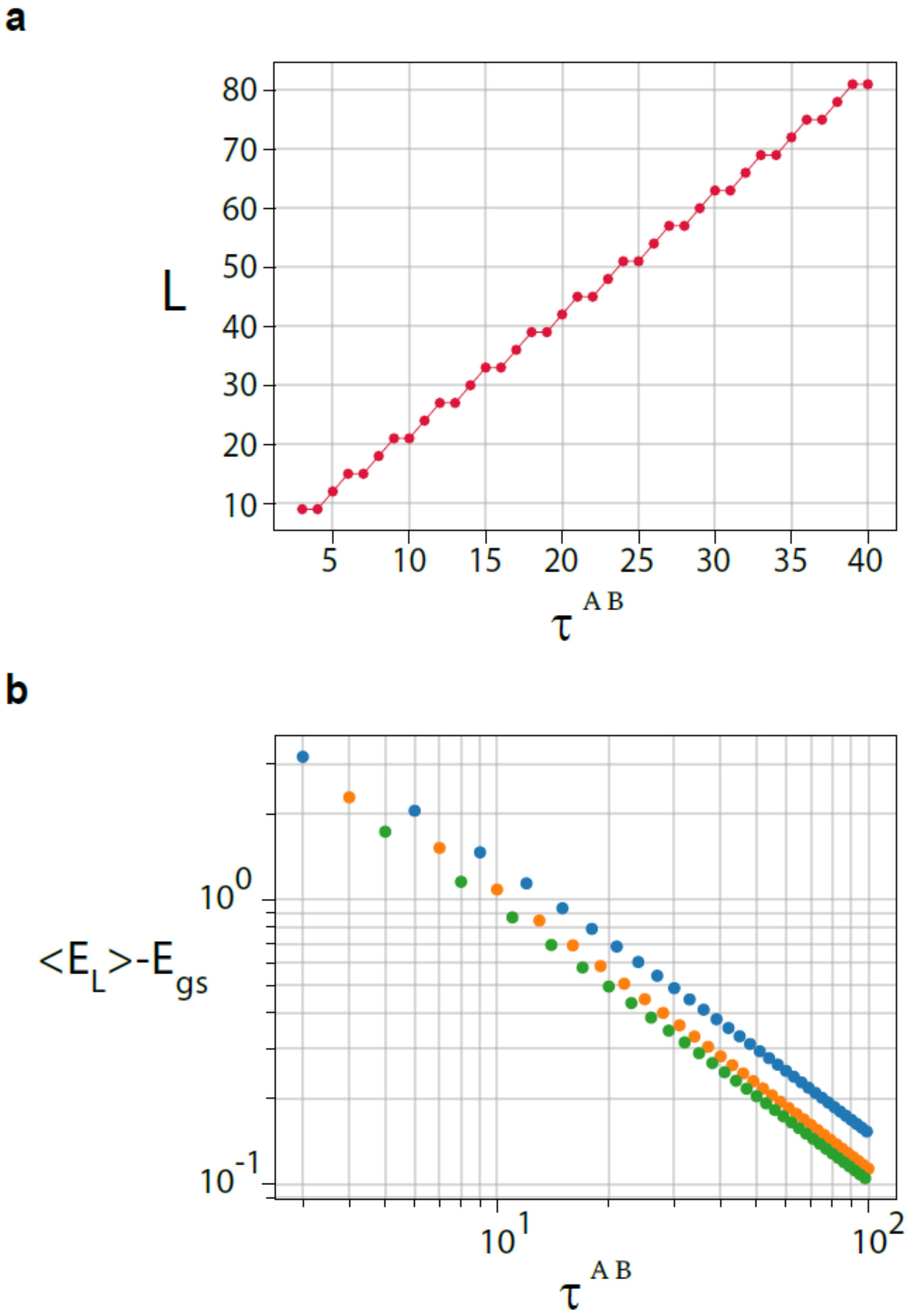

Extended Figure 1. $L$ and $< E_L >$ for a three-spin circuit (Fig. 3(a)) with integer delays. (a) $L$ as a function of $\tau^{AB} = 2 + n$ where $n$ is an integer, $\tau^{BC} = 2, \tau^{AC} = 1$, $J^{AB} = -2, J^{BC} = 1.1$, and $J^{AC} = 1$. (b) Log-log plot of $< E_L > -E_{gs}$ as a function of $L$ for the circuit in panel a, forming three lines, $3L + k, k = 0, 1, 2$, representing a power-law with $-1$ slope.

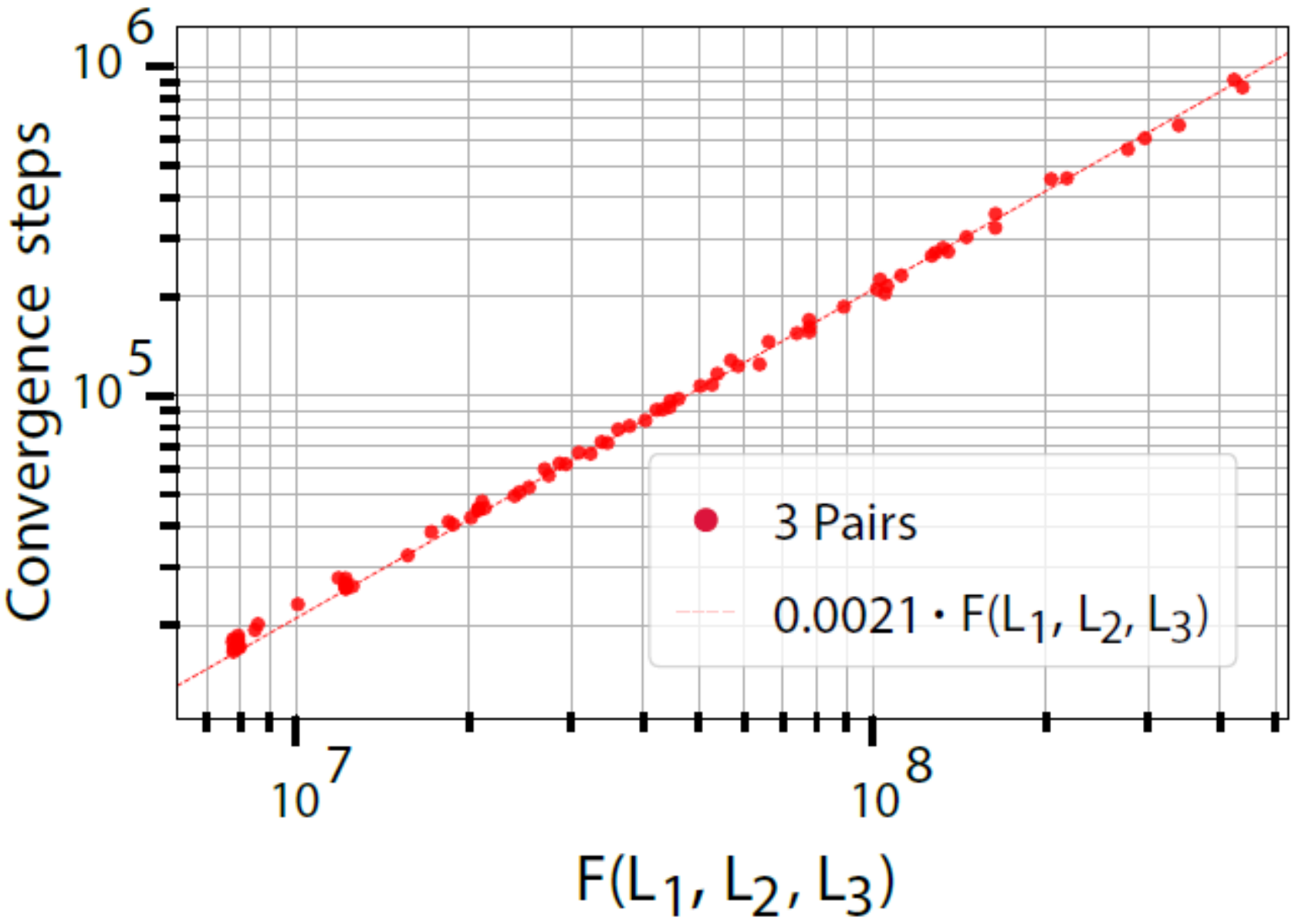

Extended Figure 2. The number of convergence steps as a function of $F(L_1, L_2, L_3)$. The short delay in each pair was set to 1, with strengths of J for the short delay and -2J for the long delay**.** The results for each point were validated across 500 simulations, each with a unique random seed.

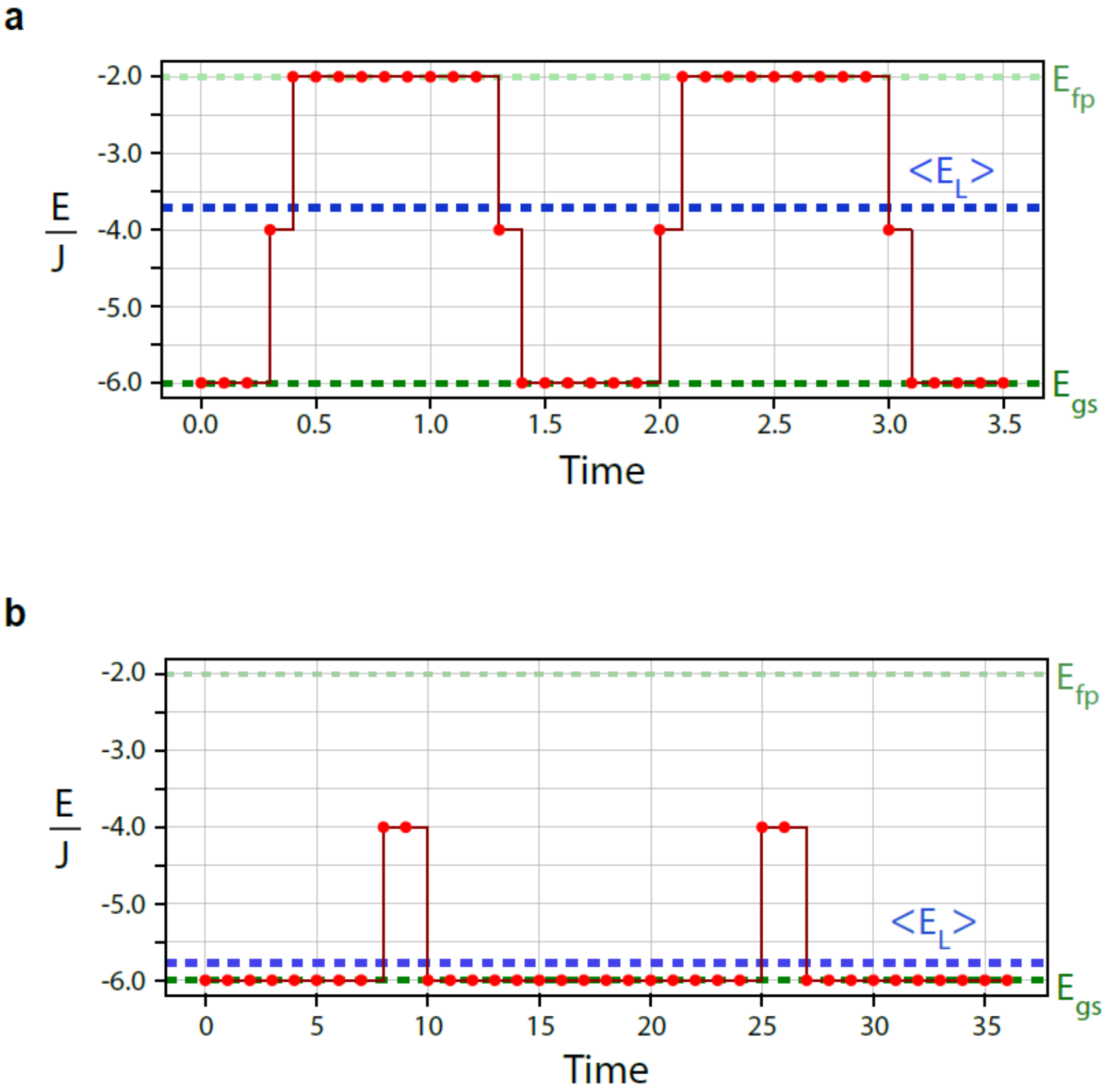

Extended Figure 3. Two-spin circuits with integer or non-integer delays can yield the same $L = 34$ but different $< E_L >$ along the loop. (a) $\tau_1^{AB} = 1$, $\tau_2^{AB} = 1.7$ $J_1^{AB} = J$, $J_2^{AB} = -2J$ and $< E_L > \approx -3.7$. (b) Similar to panel a where $\tau_2^{AB} = 17$ and $< E_L > \approx -5.8$.

| Case | $1^{st}$ pair | | $2^{nd}$ pair | | $3^{rd}$ pair | | | | |
|---|---|---|---|---|---|---|---|---|---|
| | $\tau_1$ | $L_1$ | $\tau_2$ | $L_2$ | $\tau_3$ | $L_3$ | Simulations ± SD | Approx. | $K \cdot \text{Eq.}(12)$ |
| 1 | 9.7 | 198 | 1.1 | 24 | 1.3 | 30 | 16,138 ±571 | 16,301 | 16,301 |
| 2 | 10.9 | 222 | 10.7 | 216 | 11.3 | 228 | 42,521 ±1005 | 42,123 | 42,264 |
| 3 | 9.7 | 198 | 4.7 | 96 | 2.3 | 48 | 17,026 ± 633 | 16,528 | 16,492 |

Extended Table 1. Simulation results for the number of convergence steps for three limiting cases for a circuit consisting of three pairs in series. The short delay in each pair was set to 1, with strengths of $J$ for the short delay and -2J for the long delays of each one of the three two-spin circuit. Simulation results and standard deviations (SD) were obtained using $500$ samples for each case. Approximation (Approx.) is based on the leading term in $F(L_1, L_2, L_3)$ (Eq. (12)).

The last column presents the results obtained using Eq. (12) with the fitted prefactor $K = 0.0021$ (See Extended Data Fig. 2).

## Data availability

The data supporting the findings of this study are available from the corresponding authors upon request.

## Code availability

The codes used to perform the simulations and analyze the data in this study are available from the corresponding authors upon request.

## Author contributions

Ido Kanter conceived the project, supervised all aspects of the project and wrote the draft. Yanir Harel and Shalom Rosner led all simulations at zero and finite temperatures and analyzed results. Yanir Harel analytically proved Equation (2). Shilo Glam and Tal Halevi were the main contributors to simulations and analysis of spin circuits under RSU at a zero temperature. Ronit D. Lipsker contributed to all types of simulations and visualization of the results.

## Acknowledgments

We thank Yosef Yeshurun for helpful discussions. The work is supported by Ministry of Innovation, Science and Technology [grant number 0008545].

## Competing interests

The authors declare no competing interests.

## Additional information

Correspondence and requests for materials should be addressed to Ido Kanter